\let\RindlerKernelLabel\label
\documentclass[aps,prd,reprint,amsmath,amssymb,nofootinbib,floatfix]{revtex4-2}
\ifdefined\IfFormatAtLeastTF
  \makeatletter
  \IfFormatAtLeastTF{2023-06-01}{%
    \let\label\RindlerKernelLabel
    \let\ltx@label\RindlerKernelLabel
  }{}
  \makeatother
\fi
\usepackage{lmodern}
\usepackage{mathtools,booktabs,needspace,microtype}
\usepackage{tikz}
\usepackage[unicode,hidelinks]{hyperref}
\usepackage{bookmark}
\hypersetup{pdftitle={Weyl Double Copy beyond the Petrov Classification},
 pdfauthor={Yu-Cheng Wang, Yun-Long Zhang},bookmarksopen=true,bookmarksopenlevel=1}
\newcommand{\dd}{\mathrm{d}}

\newcommand{\sig}{\Upsilon}
\newcommand{\tB}{\tilde{\omega}}
\newcommand{\tF}{\tilde{\sigma}}
\newcommand{\kap}{\sigma}

\newcommand{\tk}{\gamma}
\newcommand{\tj}{\alpha}
\newcommand{\tb}{\beta}

\newcommand{\Lam}{\lambda}
\newcommand{\gam}{\tilde{b}}
\newcommand{\tG}{\Sigma}

\begin{document}

\title{Weyl Double Copy beyond the Petrov Classification}

\author{Yu-Cheng Wang$^{1,3,4}$}
\email
{wangyucheng25@mails.ucas.ac.cn}

\author{Yun-Long Zhang$^{2,1}$}
\email
{zhangyunlong@nao.cas.cn}

\affiliation{$^{1}$ School of Fundamental Physics and Mathematical Sciences, Hangzhou Institute for Advanced Study, UCAS, Hangzhou 310024, China}
\affiliation{$^{2}$ National Astronomical Observatories, Chinese Academy of Sciences, Beijing 100101, China}
\affiliation{$^{3}$ CAS Key Laboratory of Theoretical Physics, Institute of Theoretical Physics, Chinese Academy of Sciences, Beijing 100190, China}
\affiliation{$^{4}$ Taiji Laboratory for Gravitational Wave Universe (Beijing/Hangzhou), University of Chinese Academy of Sciences, Beijing 100149, China}

\begin{abstract}
We identify and analyze two features of the Weyl double copy for relativistic Rindler fluids through second order in gradients. Gravitational fields of the same Petrov type can require different minimal double-copy structures, while those of different types can share the same minimal structure. For nonzero first-order shear and vorticity, two source-free Maxwell fields with distinct zeroth-copy scalars suffice when the pressure is constant along fluid worldlines to first order. If the pressure varies along the flow at first order, its coupling to shear changes the radial profile of the transverse tidal field and requires a third Maxwell field. We also find two type II spacetimes in which all five Weyl scalars agree at one radius, but the radial derivative of one of them differs there. Reconstructing the curvature nearby requires two Maxwell fields in one case and three in the other. Varying the divergence of the shear tensor can change the Petrov type from II to I in both cases without affecting either minimal structure.
We also construct a family of constant-pressure shear flows corresponding to spacetimes of Petrov types I and II. In both cases, a double-copy solution with three Maxwell fields  can continuously degenerate into a solution with two Maxwell fields at fixed Weyl curvature.
\end{abstract}
\maketitle
\bookmarksetup{startatroot}
\begingroup
\makeatletter
\def\toc@@font{\fontsize{8.5}{10}\selectfont}
\def\toc@pre{\toc@pre@auto\def\tocleft@pagenum{1.6em}}
\def\l@f@section{\addpenalty{\@secpenalty}\addvspace{.40em plus .5pt}}
\makeatother
\tableofcontents
\endgroup

\clubpenalty=10000\widowpenalty=8000\displaywidowpenalty=8000
\bookmarksetup{startatroot}

\section{Introduction}

The double copy first emerged as a relation between scattering amplitudes in gravity and gauge theory~\cite{klt,bcj,bcjgrav,ckreview}. In classical gravity, the Kerr--Schild double copy relates gauge fields to the metric~\cite{ks,taub,ksbg,ksmax}, while the Weyl double copy relates them to the curvature~\cite{luna,godwave,ems,emsem,derivs}. The latter expresses the Weyl spinor as a sum of symmetrized products of Maxwell spinors, each divided by a zeroth-copy scalar. Twistor methods explain the origin of these products in position space~\cite{white,twistor,locality}.
The classical double copy has also inspired a gauge-theory description of spatially flat Friedmann--Lema\^itre--Robertson--Walker cosmology~\cite{flrwbg} and its extension to cosmological perturbations~\cite{flrwpert}.

The multiplicities of the four principal null directions determine the Petrov type at a spacetime point~\cite{penrose,optics,petrov}. Pairing these directions yields two factors with the algebraic form of Maxwell spinors. In a neighborhood of the point, the source-free Maxwell equations and the scalar wave equation further constrain the tidal fields that these factors can reproduce~\cite{hanfree,hanlambda}.

The fluid/gravity correspondence allows us to vary the tidal field by changing the fluid configuration~\cite{bhmr,bmw,efo,bredberg,cmstnr}, and the associated second-order hydrodynamics has been extensively studied~\cite{brsss,haack,arbdim,hyrel,kanits,romat,logan,bhentropy,bhneut,banerjee,jensen,ricci1,ricci2,chirco,emoGB,caiGB}.
A single Maxwell field suffices for the type D and type N spacetimes associated with Rindler fluids~\cite{kmm,wang1}. For type II spacetimes, two fields sharing a scalar suffice at leading order in the near-horizon expansion~\cite{km} and at first order in the relativistic gradient expansion~\cite{wang2}. The type I Kasner vacuum admits a three-field solution~\cite{kasner}. For these constructions with several fields, it remains to determine whether fewer fields suffice.

We identify events with the same \((\tau,x,y,\tilde r)\) in the gravitational spacetime and the flat auxiliary spacetime and align their radial null tetrads. The first-order mixed product can be written as a sum of two symmetrized squares. We label each Maxwell field by its zeroth-copy scalar. Thus \(SS\) denotes two fields sharing one scalar and \(ST\) denotes two fields with distinct scalars. For nonzero first-order shear and vorticity, \(SS\) fails at second order. When does \(ST\) suffice, and when is a third Maxwell field necessary?

We compare two relativistic Rindler fluids with the same first-order shear and vorticity. Both Weyl spinors are of Petrov type II when truncated at second order. At \(r=1/2\) on a chosen radial line, the spinors agree to this order, but the radial derivatives of \(\psi_4\) differ. The minimal structure is \(ST\) at constant pressure and \(SST\) when pressure varies along fluid worldlines. In the latter case, within the expansion of Eq.~\eqref{eq:order}, we exclude all two-field solutions and all \(SSS\) solutions and give an explicit \(SST\) solution. At constant pressure, we continuously deform a particular \(SST\) solution into an \(ST\) solution via an \(SSS\) configuration at fixed Weyl curvature.
We vary the rate of pressure change along the flow and the divergence of the shear tensor independently. The coupling of pressure variations to shear can change the minimal structure from \(ST\) to \(SST\) at fixed Petrov type. A nonzero divergence can split a repeated principal null direction, changing type II to type I at fixed minimal structure.

\section{Weyl double copy for Rindler fluids}
\label{sec:wdc}
The Weyl curvature governs geodesic deviation in vacuum~\cite{pirani}. At first order in the gradient expansion for Rindler fluids, vorticity and shear determine different components of this curvature~\cite{wang1,wang2}.
We examine how their radial dependence and the principal null directions change at second order.
We place the fluid on a flat timelike cutoff surface at \(r=1\)~\cite{bkls,lysov,clyz,cai} with coordinates \(x^a=(\tau,x,y)\) and metric \(\eta_{ab}=\mathrm{diag}(-1,1,1)\).
Each boundary derivative raises the order in the gradient expansion by one. We retain the full radial dependence~\cite{cmst,emo,mo}.
We keep the Weyl curvature through second order. We denote the coefficient of order \(n\) in the gradient expansion of \(X\) by \(X^{[n]}\) and suppress the expansion parameter unless stated otherwise. Products and quotients are expanded consistently to the order retained. We write \(\partial_a\) for a boundary derivative.

Let \(p\) be the pressure and \(u^a\) the fluid velocity, normalized by \(u^au_a=-1\). We define the convective derivative \(D=u^a\partial_a\), the acceleration \(a_b=Du_b\), and the spatial projector \(h_{ab}=\eta_{ab}+u_au_b\).
The symmetric and antisymmetric parts of the spatial projection of \(\partial_a u_b\) are the expansion tensor \(K_{ab}\) and the vorticity tensor \(\Omega_{ab}\), respectively.
The shear is the trace-free part of \(K_{ab}\).
In the local rest frame the spatial indices run over \(1,2\). A subscript \(\bar m\) or \(m\) denotes contraction with \(\bar m^i=(i,1)/\sqrt2\) or its conjugate, respectively.
Since \(\bar m^i\bar m_i=0\), \(K_{\bar m\bar m}=K_{ij}\bar m^i\bar m^j\) measures only shear.

In the vacuum metric of Ref.~\cite{cmst}, let \(\tilde r=1+p^2(r-1)>0\).
Conservation of the stress-energy tensor implies that the expansion scalar \(\partial_a u^a\) first appears at second order~\cite{by,cmst,emo}. To this order, \(W_a=h_a{}^bh^{ce}\partial_c K_{eb}\) is therefore the divergence of the shear tensor.
With \(H_{ab}=h_a{}^ch_b{}^e\partial_c\partial_e\ln p\) and \([K,\Omega]=K\Omega-\Omega K\), the Weyl scalars in the radial Newman--Penrose null tetrad~\cite{np,ghp} are
\begin{equation}
\label{eq:radial}
\begin{aligned}
\Psi_0&=0,\qquad
\Psi_1=\sqrt{\frac{\tilde r}{2}}W_m,\\
\Psi_2&=\frac{ip}{2}\Omega_{12}
-\frac14K_{ij}K^{ij}
-\frac34(\tilde r-1)\Omega_{ij}\Omega^{ij},\\
\Psi_3&=
\frac{(\tilde r-2)W_{\bar m}
+6(\tilde r-1)\Omega_{\bar m j}a^j}
{\sqrt{2\tilde r}},\\
\Psi_4&=\frac{pK_{\bar m\bar m}}{\tilde r}+
\frac{2(H_{\bar m\bar m}-a_{\bar m}^2)}
{\tilde r}
+\frac{2-\tilde r}{\tilde r}[K,\Omega]_{\bar m\bar m}\\
&\quad+\frac{2(2\tilde r-1)}{\tilde r^2}
(D\ln p)K_{\bar m\bar m}.
\end{aligned}
\end{equation}
At first order, vorticity generates \(\Psi_2\) and shear generates \(\Psi_4\).
At second order, the divergence of the shear tensor generates \(\Psi_1\), while pressure variations along the flow enter \(\Psi_4\) through the coupling \((D\ln p)K_{\bar m\bar m}\).
The coefficient of this term changes sign at \(\tilde r=1/2\). The term vanishes there even when its radial derivative is nonzero.

To compare the curvature at different radii, we specify how we identify points and align the tetrads in the two spacetimes.
Let \(p_*>0\) be the zeroth-order pressure at the reference point. We use this constant value on the flat auxiliary background.
We use light-cone coordinates \(V=2e^{p_*\tau/2}\), \(U=-4\tilde r/V\) and describe the transverse plane by \(s=p_*(y-ix)\) and its complex conjugate \(\bar s=p_*(y+ix)\).
The auxiliary metric is \(p_*^{-2}(-dU\,dV+ds\,d\bar s)\).
We identify points with equal \((\tau,x,y,\tilde r)\) and align the radial null tetrads.
On each surface of constant radius we choose the two radial null directions and fix the orientation of the transverse frame.
In the flat auxiliary spacetime, this radial tetrad is adapted to the local rest frame of a uniformly accelerated observer.
A Lorentz boost in the radial direction at each radius gives the Weyl scalars in a common inertial frame,
\begin{equation}
\label{eq:radial-boost}
 {\Lam}=\frac{2\sqrt{\tilde r}}{V},\qquad
 \psi_n={\Lam}^{n-2}\Psi_n,\quad n=0,\ldots,4.
\end{equation}
Vorticity and shear determine \(\psi_2\) and \(\psi_4\), respectively, at first order. We write
\begin{equation}
\label{eq:first-order-coefficients}
\begin{aligned}
 \omega&=\Omega_{12}^{[1]},&
 {\tB}&=6\psi_2^{[1]}=3ip_*\omega,\\
 {\kap}&=K_{\bar m\bar m}^{[1]},&
 {\tF}&=V^2\psi_4^{[1]}=4p_*{\kap}.
\end{aligned}
\end{equation}
Variations of \(\omega\) and \({\kap}\) enter at the next order in gradients.
Along a radial null ray, \(U\) varies with radius at fixed \(V,s\), or equivalently at fixed boundary time \(\tau\) and transverse position \((x,y)\). The first-order terms \(\psi_2^{[1]}\) and \(\psi_4^{[1]}\) are constant along the ray, whereas the second-order corrections can vary with radius.

\begingroup\rightskip=0pt plus .35em
The complex coordinate \(\zeta\) labels null directions on the celestial sphere, with \(\zeta=0\) corresponding to the radial direction. The principal null directions satisfy \(C(\zeta)=0\)~\cite{penrose,np,optics}. 
The four principal null directions are labeled by \(\zeta_i\) (\(i=1,2,3,4\)) and satisfy \(C(\zeta_i)=0\). The Weyl polynomial and its first-order term are
\begin{equation}
\label{eq:weyl-polynomial}
\begin{aligned}
C(\zeta)&=\psi_0+4\psi_1\zeta+6\psi_2\zeta^2
+4\psi_3\zeta^3+\psi_4\zeta^4,\\
 C^{[1]}&=\zeta^2\left({\tB}+\frac{{\tF}\zeta^2}{V^2}\right).
\end{aligned}
\end{equation}
For \(\omega{\kap}\ne0\), two of the four principal null directions coincide along the radial direction and the other two are distinct. The spacetime is therefore of Petrov type II at first order.
Since \(\psi_0\) still vanishes at second order, one of the coincident directions remains radial while the other can shift away from it. The Weyl polynomial truncated at second order gives the radial direction and the leading displacement of the other direction,
\begin{equation}
\label{eq:root}
\zeta_1=0,\qquad
\zeta_2^{[1]}=-\frac{4\psi_1^{[2]}}{\tB}.
\end{equation}
\endgroup
Since \(4\psi_1^{[2]}=\sqrt2 VW_m^{[2]}\), a nonzero second-order divergence \(W_a\) of the shear tensor splits the repeated principal null direction and changes the Petrov type from II to I.
Hereafter we classify the Weyl spinor truncated at second order.

\subsection{Petrov type I spacetime}
The superscript \((I)\), with \(I=1,2,3\), labels the Maxwell fields. At first order, field 1 accounts for the vorticity contribution to the curvature, while fields 2 and 3 share the shear contribution. The divergence of the shear tensor that splits the repeated principal null direction also generates a transverse component of field 1.
We use the Newman--Penrose conventions of Ref.~\cite{wang2} and denote the Maxwell scalars in the inertial frame by \(\Phi_n^{(I)}\). Using the same \(\zeta\) as in \(C(\zeta)\), we define
\begin{equation}
\label{eq:maxwell-polynomial}
\begin{aligned}
\widetilde{\boldsymbol\Phi}^{(I)}&=(\Phi_0^{(I)},-\Phi_1^{(I)},\Phi_2^{(I)}),\\
f_I(\zeta)&=\Phi_0^{(I)}-2\Phi_1^{(I)}\zeta+\Phi_2^{(I)}\zeta^2.
\end{aligned}
\end{equation}
Here \(\widetilde\Phi_n^{(I)}=(-1)^n\Phi_n^{(I)}\) for \(n=0,1,2\). The minus sign follows from the projection in Sec.~\ref{sec:radial-fields}.
For nonzero first-order vorticity and shear, the Weyl double copy through second order is
\begin{equation}
\label{eq:copy}
C(\zeta)=
\frac{f_1(\zeta)^2+f_2(\zeta)^2}{S}
+\frac{f_3(\zeta)^2}{T},
\end{equation}
where the squares of the polynomials correspond to fully symmetrized spinor products.
The zeroth-copy scalars \(S_I\) associated with the three fields are \((S_1,S_2,S_3)=(S,S,T)\). The Maxwell fields satisfy the source-free Maxwell equations and the scalars satisfy the wave equation on the same flat background. Hats denote operators on this background.

We take the leading term of the zeroth-copy scalar \(T\) to be
\(T^{[0]}={\tF}V-\frac{{\gam}^2V^5}{\tB}\),
where the nonzero constant \({\gam}\) determines how fields 2 and 3 share the leading shear contribution. We choose \({\gam}\) so that \(T^{[0]}\) is nonzero throughout the neighborhood of interest.
The leading Maxwell spinors and scalars reproduce the first-order curvature. At second order, the cross terms between the leading spinors and their first corrections contribute together with the scalar corrections. We write the retained terms as sums, suppressing the powers of the expansion parameter displayed in Eq.~\eqref{eq:order}. The three coefficient vectors are
\begin{equation}
\label{eq:single}
\begin{aligned}
\widetilde{\boldsymbol\Phi}^{(1)}
&=(0,1/2,0)+\boldsymbol\mu,\\
\widetilde{\boldsymbol\Phi}^{(2)}
&=(0,0,{\gam} V/{\tB})+\boldsymbol\nu,\\
\widetilde{\boldsymbol\Phi}^{(3)}
&=(0,0,T^{[0]}V^{-3/2}).
\end{aligned}
\end{equation}
Here \(\boldsymbol\mu\) and \(\boldsymbol\nu\) are the first corrections. Field 3 has no such correction in this solution. Since \(UV=-4\tilde r\), we can write the relevant components of Eq.~\eqref{eq:radial} in terms of three constants \({c_v},{c_2},{c_u}\) as
\begin{equation}
\label{eq:odd}
 4\psi_1^{[2]}={c_v}V,\qquad 4\psi_3^{[2]}={c_2}/V+{c_u}U,
\end{equation}
where \(c_v=\sqrt{2}W_m^{[2]}\) determines the displacement of the principal null direction in Eq.~\eqref{eq:root}. The divergence of the shear tensor and the coupling between vorticity and acceleration both contribute to \({c_2}\) and \({c_u}\).
The corrections \(\boldsymbol\mu\) and \(\boldsymbol\nu\) are
\begin{equation}
\label{eq:corrections}
\begin{aligned}
\boldsymbol\mu
&=\frac{1}{2{\tB}}
\left({c_v}V,\,{c_v}\bar s+{c_u}s,\,\frac{{c_2}+{c_u}UV}{V}
+\frac{{\tB}{\tF}s}{6p_*^2V}
\right),\\[6pt]
\boldsymbol\nu
&=-\frac{{\tB}}{24{\gam} p_*^2}
\left(3{\tB}U,\,\frac{{\tF}s}{V^2},\,\frac{{\tF}}{V^2}
\left[U-\frac{2|s|^2}{V}\right]
\right).
\end{aligned}
\end{equation}
The leading coefficient of \(S\) and the first corrections to \(S\) and \(T\) are
\begin{equation}
\label{eq:zero}
\begin{aligned}
 S^{[0]}&={\tB}^{-1},\quad S^{[1]}={\sig},\quad T^{[1]}=\chi,\\
 {\sig}&=\frac{4{\tB}\mu_1+2{\gam} V\nu_0-6\psi_2^{[2]}}{{\tB}^2},\\
 \chi&=V^3(2{\gam} V\nu_2-{\gam}^2 V^2{\sig}-\psi_4^{[2]}).
\end{aligned}
\end{equation}
The correction \(\nu_0\) to field 2 accounts for the part of \(6\psi_2^{[2]}\) that varies with radius, denoted by the superscript \(\mathrm{rad}\),
\begin{equation}
\label{eq:amplitudes}
 6\bigl(\psi_2^{[2]}\bigr)^{\mathrm{rad}}=2{\gam} V\nu_0
 =\frac94\omega^2 UV .
\end{equation}

\subsection{Single-copy Maxwell fields}
\label{sec:radial-fields}
To compare our Maxwell fields with those obtained for spacetimes of Petrov types D, N, and II~\cite{wang1,wang2}, we use the same radial null coframe on the auxiliary background.
In terms of the auxiliary radius \(r_*\), defined by \(\tilde r=1+p_*^2(r_*-1)\), this coframe is
\begin{equation}
\label{eq:coframe}
\begin{aligned}
 \ell&=-\sqrt{\tilde r/2}\,\dd\tau,\qquad
 n=\ell+p_*\sqrt{2/\tilde r}\,\dd r_*,\\
 m&=(-i\,\dd x+\dd y)/\sqrt2,\qquad \bar m=m^* .
\end{aligned}
\end{equation}
We normalize the spin dyad by \(o_A\iota^A=1\). In the conventions of Ref.~\cite{wang2}, the Maxwell spinor is
\begin{equation}
\label{eq:spinframe}
 f^{(I)}_{AB}=P^{(I)}o_{(A}\iota_{B)}
 +Q^{(I)}o_Ao_B+R^{(I)}\iota_A\iota_B .
\end{equation}
The coefficients \(P^{(I)},Q^{(I)},R^{(I)}\) determine the real electromagnetic field strength two-form
\begin{equation}
\label{eq:realF}
\begin{aligned}
 F^{(I)}=\operatorname{Re}\big[&
 P^{(I)}(m\wedge\bar m-\ell\wedge n)\\
 &+2Q^{(I)}\ell\wedge m-2R^{(I)}n\wedge\bar m\big].
\end{aligned}
\end{equation}
Projecting the field strength onto the radial null tetrad gives~\cite{wang2}
\begin{equation}
\label{eq:radial-phi-one}
2\Phi_{1,\rm R}^{(I)}=F^{(I)}(n,\ell)+F^{(I)}(m,\bar m)=-P^{(I)}.
\end{equation}
The boost from the inertial frame gives
\begin{equation}
\label{eq:frame-components}
\begin{aligned}
P^{(I)}&=-2\Phi_1^{(I)}=2\widetilde\Phi_1^{(I)},\\
Q^{(I)}&=\Phi_2^{(I)}/{\Lam},\qquad
R^{(I)}={\Lam}\Phi_0^{(I)}.
\end{aligned}
\end{equation}
We apply the same null rotation on both sides, keeping \(n\) fixed and using the parameter \({\Lam} \zeta\).
With \(\xi^A=o^A-{\Lam} \zeta\,\iota^A\), contracting Eq.~\eqref{eq:spinframe} with \(\xi^A\xi^B\) gives
\begin{equation}
\label{eq:null-rotation}
R^{(I)}+P^{(I)}{\Lam} \zeta+Q^{(I)}({\Lam} \zeta)^2
={\Lam} f_I(\zeta).
\end{equation}
The corresponding contraction of the Weyl spinor gives \({\Lam}^2 C(\zeta)\).
Thus both sides of Eq.~\eqref{eq:copy} refer to the same null direction.

In each of the following triples, the entries are ordered by field index. At leading order only the constant in \(P^{(1)}\), the term proportional to \(\gam\) in \(Q^{(2)}\), and \(Q^{(3)}\) contribute. The remaining nonzero terms are first corrections.

\needspace{5\baselineskip}
\begin{equation}
\label{eq:pqr}
\begin{aligned}
P&=\left(1+\frac{c_v\bar s+c_u s}{{\tB}},\;
 -\frac{i\omega{\kap} s}{{\gam} V^2},\;0\right),\\[5pt]
Q&=\frac{1}{\sqrt{\tilde r}}
 \biggl(\frac{c_2+c_u UV+2i\omega{\kap} s}{4{\tB}},\\[4pt]
&\hphantom{{}=\frac{1}{\sqrt{\tilde r}}\biggl(}
 \frac{{\gam} V^2}{2{\tB}}
 -\frac{i\omega{\kap}(UV-2|s|^2)}{4{\gam} V^2},\;
 \frac{T^{[0]}}{2\sqrt V}\biggr),\\[5pt]
R&=\sqrt{\tilde r}
 \left(\frac{c_v}{{\tB}},\;
 \frac{9\omega^2 UV}{4{\gam} V^2},\;0\right).
\end{aligned}
\end{equation}
Using these components in Eq.~\eqref{eq:realF}, we verify that each field satisfies
\begin{equation}
\label{eq:sourcefree}
 \dd F^{(I)}=0,\qquad \hat\nabla_\mu F^{(I)\mu\nu}=0 .
\end{equation}

In the radial frame, \(P^{(I)}\) is the longitudinal component and \(Q^{(I)},R^{(I)}\) are the transverse components. They correspond to the coefficients \(\widetilde\Phi_1^{(I)},\widetilde\Phi_2^{(I)},\widetilde\Phi_0^{(I)}\) in the inertial frame, respectively.
In the auxiliary inertial frame, let \(Z=(U-V)/(2p_*)\). Fields with only a \(Q^{(I)}\) or an \(R^{(I)}\) component propagate along \(+Z\) or \(-Z\), respectively.

As the divergence of the shear tensor tends to zero, \(R^{(1)}\) vanishes, but \(Q^{(2)}R^{(2)}\) still reproduces the radial term due to vorticity squared (Table~\ref{tab:roles}). Thus the principal null directions can merge while pressure variations still affect the transverse tidal field.

\begin{table}[htbp]
\caption{Maxwell fields and their zeroth-copy scalars in the \(SST\) solution of Eq.~\eqref{eq:single}. In this solution all \(R\) components vanish at leading order.}
\label{tab:roles}
\centering\footnotesize
\setlength{\tabcolsep}{2pt}
\renewcommand{\arraystretch}{1.34}
\begin{tabular*}{.99\columnwidth}{@{\extracolsep{\fill}}cccc@{}}
\toprule
Field & Leading component & \(R\) component & Weyl term\\
\midrule
\(1\;(S)\) & \(P^{(1)}\) & \(R^{(1)}\propto W_m^{[2]}\) & \({c_v}V/4\to\psi_1^{[2]}\)\\
\(2\;(S)\) & \(Q^{(2)}\) & \(R^{(2)}\propto\omega^2\) & \(3\omega^2 UV/8\to\psi_2^{[2]}\)\\
\(3\;(T)\) & \(Q^{(3)}\) & \(R^{(3)}=0\) & \(-\chi/V^3\to\psi_4^{[2]}\)\\
\bottomrule
\end{tabular*}
\end{table}

\subsection{Petrov type II limit}
Consider a family of linear shear flows. At first order, fluid layers at different \(y\) move along \(x\) with velocities proportional to \(y\), producing both shear and vorticity.
We set \(p_*=1\). The real parameter \({\tk}\ne0\) is the first-order velocity gradient across the fluid layers. Two further real parameters, \({\tj}\) and \({\tb}\), control pressure variations along the flow and the divergence of the shear tensor, respectively. In the velocity and pressure profiles below, each factor of \(\tk\) or \(\tj\) counts as one gradient and each factor of \(\tb\) as two. With \(u^\tau\) fixed by normalization, we have
\begin{equation}
\label{eq:flow}
\begin{aligned}
p&=e^{{\tj}\tau},\\
u^x&={\tk}y+{\tk}^2 x/2-{\tj}{\tk}\tau y,\\
u^y&={\tk}^2 y/2+{\tb}(\tau+x^2/2).
\end{aligned}
\end{equation}
Expanding the exponential through \({\tj}^2\tau^2/2\), we find that the stress-energy tensor is conserved through second order.
At \(\tau=x=y=0\) the fluid is instantaneously at rest and \(p=1\).
The three parameters are related to the velocity gradient, the fractional rate of pressure change along a fluid worldline, and the divergence of the shear tensor by
\begin{equation}
\label{eq:flow-parameters}
 {\tk}=(\partial_y u^x)^{[1]},\quad
 {\tj}=(D\ln p)^{[1]},\quad
 {\tb}=2W_y^{[2]}.
\end{equation}
The first-order vorticity \(\omega=-{\tk}/2\) and shear \({\kap}=i{\tk}/2\) depend only on \({\tk}\). The term \(-{\tj}{\tk}\tau y\) in \(u^x\) compensates for the pressure variation, so \((p\,\partial_y u^x)^{[2]}=0\).
In \(u^y\), the term \({\tb} x^2/2\) gives the shear a transverse gradient. We can thus vary the rate of pressure change along the flow and the divergence of the shear tensor independently at fixed first-order vorticity and shear. From Eqs.~\eqref{eq:radial} and~\eqref{eq:root}, we obtain
\begin{equation}
\label{eq:beta}
\psi_1^{[2]}=\frac{{\tb}V}{8},\qquad
 \zeta_2^{[1]}=-\frac{i{\tb}V}{3{\tk}}.
\end{equation}
As the divergence of the shear tensor tends to zero (\({\tb}\to0\)), the displaced principal null direction again coincides with the radial one. The other two remain distinct.
The spacetime is then of Petrov type II, with \(\psi_0=\psi_1=\psi_3=0\) through second order.
At fixed boundary time and transverse position, the second-order corrections to the two remaining Weyl scalars are
\begin{equation}
\label{eq:profileII}
\begin{aligned}
\psi_2^{[2]}&={\tk}^2(1/4+3UV/32),\\
V^2\psi_4^{[2]}&=-4{\tk}^2-{\tk}^2 UV/2+8i{\tj}{\tk}(1+2/(UV)),
\end{aligned}
\end{equation}
where the terms linear in \(UV\) in \(\psi_2^{[2]}\) and \(V^2\psi_4^{[2]}\) arise from vorticity squared and from the coupling of vorticity to shear, respectively.
Pressure variations along the flow affect only \(V^2\psi_4^{[2]}\), adding a constant term and a term inversely proportional to \(UV\).

The three-field solution remains valid in the type II limit for any value of \({\tj}\).
With \({\tB}=-3i{\tk}/2\) and \({\tF}=2i{\tk}\), Eqs.~\eqref{eq:corrections} and~\eqref{eq:zero} give
\begin{equation}
\label{eq:reduced}
\begin{aligned}
\boldsymbol\mu&=(0,0,i{\tk}s/(6V)),\\
S^{[0]}&=\frac{2i}{3{\tk}},\qquad {\sig}=\frac23.
\end{aligned}
\end{equation}
As \({\tj}\) varies, we need only adjust the first correction to the zeroth-copy scalar \(T\) of field 3 to reproduce the new curvature profile. Can two Maxwell fields reproduce both radial profiles simultaneously?

\section{Minimal double-copy structure for type II spacetimes}
The first-order solution for type II spacetimes~\cite{km,wang2} involves two Maxwell spinors \(X,Y\) and a single zeroth-copy scalar \(S\). Their mixed product satisfies
\begin{equation}
\label{eq:mixed}
\frac{XY}{S}
=\frac{[(X+Y)/2]^2+[i(X-Y)/2]^2}{S}.
\end{equation}
This change of basis and its inverse have constant coefficients and therefore preserve Maxwell's equations. We now ask whether the two Maxwell fields can still share a single zeroth-copy scalar at second order, as required for \(SS\).

At a spacetime point, a type II Weyl spinor admits an algebraic factorization~\cite{penrose,twistor,km}. In an \(ST\) solution, rescaling the second spinor by \(\sqrt{S/T}\) gives both terms the same denominator \(S\). If \(S/T\) varies with radius, derivatives of the rescaling factor can cause the new spinor to violate Maxwell's equations.

The Maxwell fields and their zeroth-copy scalars must reproduce all five Weyl scalars through second order in gradients at every point in the region of interest. To specify the class of solutions considered here, we restore the dimensionless gradient expansion parameter \(\epsilon\sim O(\partial)\) in Eqs.~\eqref{eq:single} and~\eqref{eq:zero}. To the orders needed for the curvature, each Maxwell polynomial and its scalar take the form
\begin{equation}
\label{eq:order}
\begin{aligned}
 f_I(\zeta)&=\sqrt{\epsilon}\bigl[s_I D_I(\zeta)+\epsilon M_I(\zeta)\bigr],\\
 S_I&=s_I+\epsilon\,{\sig}_I.
\end{aligned}
\end{equation}
Here \(s_I\) is nowhere zero in the neighborhood, \(s_I D_I\) is the leading Maxwell polynomial and is not identically zero, and \(M_I\) is its first correction. The Maxwell equations and the scalar wave equation hold order by order. We assume the powers shown in Eq.~\eqref{eq:order} and allow contributions from different fields to cancel. For the \(SST\) solution in Eq.~\eqref{eq:copy}, \(({\sig}_1,{\sig}_2,{\sig}_3)=({\sig},{\sig},\chi)\).

\subsection{Two Maxwell fields at constant pressure}

Consider a fluid at constant pressure with a shear tensor of vanishing divergence (\({\tj}={\tb}=0\)). The first-order vorticity and shear are both nonzero, and the spacetime remains of Petrov type II through second order.
At first order the curvature components generated by vorticity and shear satisfy \(V^2\psi_4^{[1]}=-8\psi_2^{[1]}\). At second order, vorticity squared and the coupling of vorticity to shear modify the radial profiles of \(\psi_2\) and \(\psi_4\), respectively. From Eq.~\eqref{eq:profileII} we obtain the radially varying terms
\begin{equation}
\label{eq:constant-pressure-profiles}
\left(\psi_2^{[2]}\right)^{\mathrm{rad}}
=\frac{3{\tk}^2UV}{32},
\qquad
\left(V^2\psi_4^{[2]}\right)^{\mathrm{rad}}
=-\frac{{\tk}^2UV}{2}.
\end{equation}
A change in the common zeroth-copy scalar produces the same fractional change in both curvature components. The corrections to the Maxwell fields must therefore account for the difference
\begin{equation}
\label{eq:profile-shift}
\left(V^2\psi_4^{[2]}+8\psi_2^{[2]}\right)^{\mathrm{rad}}
=\frac{{\tk}^2UV}{4}.
\end{equation}
In the mixed double copy, the two coincident radial principal null directions may both belong to one Maxwell spinor, or each spinor may have one of them. The source-free field equations constrain both possibilities even when we allow the leading Maxwell fields to vary.

In the first case, Maxwell's equations require the mixed derivative of this difference with respect to \(U,V\) to vanish. The actual value is \({\tk}^2/4\).
In the second case, we can choose field 1 to be purely longitudinal and field 2 purely transverse at leading order. To reproduce the contribution from vorticity squared,
the transverse correction \(n_0\equiv M_2(0)\) to field 2
must satisfy \(\partial_U n_0\propto V^2\).Once the other curvature components are matched, however, the source-free field equations require this derivative to be independent of \(V\).
Thus two Maxwell fields sharing one zeroth-copy scalar cannot reproduce both radial profiles.

We therefore use an \(ST\) structure, with zeroth-copy scalars \(S\) and \(T\) for fields 1 and 2, respectively. At leading order, field 1 has only the longitudinal component \(P^{(1)}\) and field 2 only the transverse component \(Q^{(2)}\). The first-order correction to \(T\) affects only \(\psi_4\), allowing us to adjust the transverse tidal field without changing the radial profile of \(\psi_2\).
Field 1 retains \(S\) from Eq.~\eqref{eq:reduced}. In this \(ST\) solution, \(T\) belongs to field 2 and has coefficients
\begin{equation}
\label{eq:st}
T^{[0]}=\frac{2i{\tk}}{{\gam}^2 V^4},\qquad
 T^{[1]}=\frac{{\tk}^2(4-UV+3|s|^2)}{{\gam}^2 V^4}.
\end{equation}
In the wave equation for \(T^{[1]}\), the contributions of \(3|s|^2\) and \(-UV\) cancel. The cross term between the two transverse components of field 2 still reproduces the contribution of vorticity squared to \(\psi_2\).

The principal null directions of the symmetrized square of a single Maxwell spinor coincide in pairs. Such a square cannot reproduce the two simple principal null directions of a type II spacetime. At least two Maxwell fields are therefore necessary. At constant pressure, two fields still suffice at second order, but they must have distinct zeroth-copy scalars. The minimal structure changes from \(SS\) at first order to \(ST\) at second order.

\subsection{The third Maxwell field}

When the shear tensor has zero divergence (\({\tb}=0\)), we can vary the pressure along fluid worldlines (\({\tj}\ne0\)) at fixed velocity gradient \({\tk}\). The first-order vorticity and shear are unchanged, and the spacetime remains of type II.
In Eq.~\eqref{eq:profileII}, \(\psi_2^{[2]}\) is unchanged, while \(\psi_4^{[2]}\) acquires two terms, \(8i{\tj}{\tk}/V^2\) and \({\tG}/(UV^3)\), where \({\tG}=16i{\tj}{\tk}\). Only the latter depends on the radius.

Three combinations of leading Maxwell components can reproduce the first-order Weyl curvature.
In the first, field 1 has only the longitudinal component \(P^{(1)}\) and field 2 only the transverse component \(Q^{(2)}\).
In the second, both fields have \(P^{(I)}\) and \(Q^{(I)}\) components, with \(R^{(1)}=R^{(2)}=0\).
In the third, both longitudinal components vanish, \(P^{(1)}=P^{(2)}=0\), and the contributions of the nonzero transverse components \(R^{(1)}\) and \(R^{(2)}\) to \(\psi_0\) cancel at first order,
\begin{equation}
\label{eq:transverse-cancellation}
 \left(\frac{(R^{(1)})^2}{S^{[0]}}
       +\frac{(R^{(2)})^2}{T^{[0]}}\right)^{[1]}=0.
\end{equation}
For \({\tj}\ne0\), the curvature matching conditions, the source-free Maxwell equations, and the scalar wave equation rule out all three cases. Even with distinct zeroth-copy scalars, two Maxwell fields cannot reproduce the additional \(1/(UV^3)\) term in \(\psi_4\) while keeping \(\psi_2\) unchanged.
This term arises from the coupling between the rate of pressure change along the flow and the shear. The same coupling enters the fluid stress at second order~\cite{cmst,emo}. For the fluid in Eq.~\eqref{eq:flow}, the coefficient of this radial~term~is
\begin{equation}
\label{eq:pressure-coupling}
{\tG}=32(D\ln p)^{[1]}K_{\bar m\bar m}^{[1]}=16i{\tj}{\tk}.
\end{equation}
A third Maxwell field is therefore needed to reproduce this contribution to the curvature. In the \(SST\) solution, the third Maxwell field has only the transverse component \(Q^{(3)}\), and the leading term \(T^{[0]}\) of its zeroth-copy scalar \(T\) is independent of \({\tj}\). Let \(\chi({\tj})\) and \(\chi(0)\) denote the first correction \(T^{[1]}\) for varying and constant pressure, respectively. From Eq.~\eqref{eq:zero},
\begin{equation}
\label{eq:pressure}
\begin{aligned}
 \chi({\tj})-\chi(0)
 &=-8i{\tj}{\tk}\left(V+\frac{2}{U}\right),\\
 \psi_4^{[2]}({\tj})-\psi_4^{[2]}(0)
 &=-\frac{\chi({\tj})-\chi(0)}{V^3}\\
 &=\frac{8i{\tj}{\tk}}{V^2}+\frac{{\tG}}{UV^3}.
\end{aligned}
\end{equation}
The first correction \(\chi\) to the scalar of field 3 thus reproduces the effect of pressure variations on \(\psi_4\) without changing \(\psi_2\). All three Maxwell fields and the scalar \(S\) remain unchanged.

\section{Continuous degeneration at fixed Weyl curvature}

For the Rindler fluid in Eq.~\eqref{eq:flow} with vanishing divergence of the shear tensor (\({\tb}=0\)), the spacetime is of type II. We let \({\tj}\) tend to zero at fixed velocity gradient \({\tk}\ne0\). The coupling of pressure variations to shear then ceases to contribute to the fluid stress and to \(\psi_4\).

The resulting constant-pressure solution (\(p=1\)) describes simple shear at first order. Fluid layers at different \(y\) slide past one another along \(x\), so fluid elements deform and rotate. Both the shear \({\kap}=i{\tk}/2\) and the vorticity \(\omega=-{\tk}/2\) are nonzero.

Two Maxwell fields suffice to reconstruct the curvature of this type II spacetime, yet the third field in Eq.~\eqref{eq:single} remains nonzero. Can we continuously reduce the third field to zero while keeping the fluid velocity, pressure, and Weyl curvature fixed?

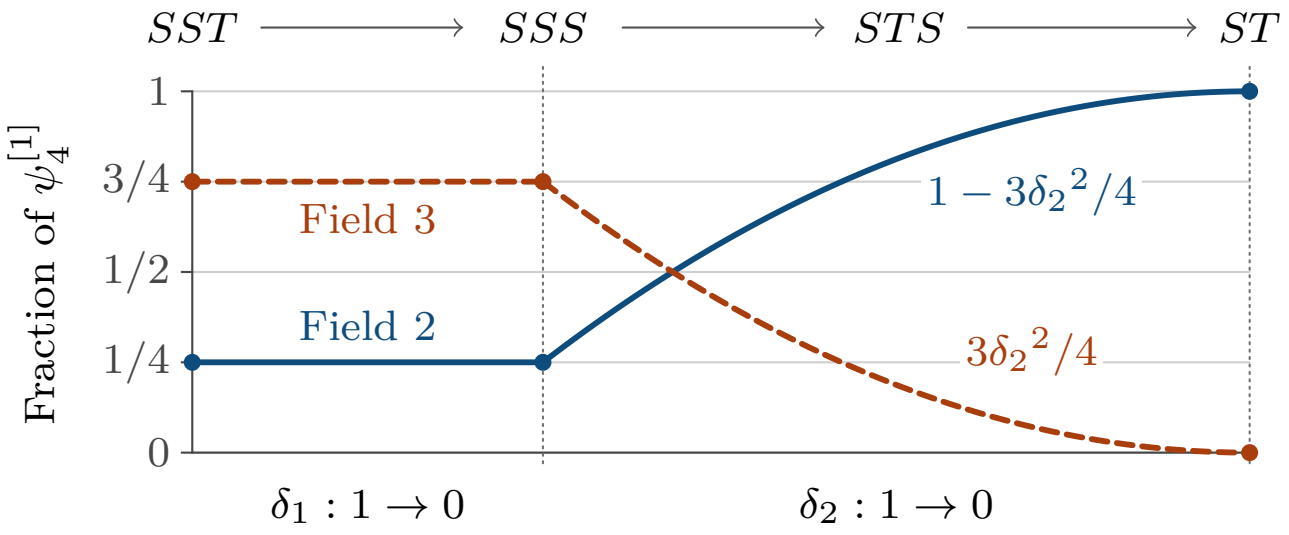
\begin{figure}[t]
\centering
\begin{tikzpicture}[x=1pt,y=1pt,font=\footnotesize,inner sep=1pt,line cap=round]
  \definecolor{second}{RGB}{13,76,125}
  \definecolor{third}{RGB}{168,62,14}
  \foreach \y/\v in {0/0,17/{1/4},34/{1/2},51/{3/4},68/1}{
    \draw[black!19,thin] (0,\y)--(199,\y);
    \draw[black!72,thin] (-2,\y)--(0,\y) node[left=3pt]{\(\v\)};
  }
  \draw[black!72,thin] (0,68)--(0,0)--(199,0);
  \draw[black!55,densely dotted] (66,-2)--(66,73);
  \draw[black!55,densely dotted] (199,-2)--(199,73);
  \node[rotate=90] at (-29,34) {Fraction of \(\psi_4^{[1]}\)};
  \foreach \x/\lab in {0/SST,66/SSS,133/STS,199/ST}{
    \node at (\x,80) {\(\lab\)};
  }
  \foreach \a/\b in {13/51,81/119,146/189}{
    \draw[->,black!68,thin] (\a,80)--(\b,80);
  }
  \draw[second,line width=1.1pt] (0,17)--(66,17);
  \draw[third,line width=1.1pt,dash pattern=on 3pt off 1.8pt] (0,51)--(66,51);
  \draw[second,line width=1.1pt] plot[domain=0:1,samples=70] ({66+133*\x},{68-51*(1-\x)^2});
  \draw[third,line width=1.1pt,dash pattern=on 3pt off 1.8pt] plot[domain=0:1,samples=70] ({66+133*\x},{51*(1-\x)^2});
  \foreach \x/\y in {0/17,66/17,199/68}{\fill[second] (\x,\y) circle(1.6pt);}
  \foreach \x/\y in {0/51,66/51,199/0}{\fill[third] (\x,\y) circle(1.6pt);}
  \node[second,fill=white] at (33,24) {Field 2};
  \node[third,fill=white] at (33,44) {Field 3};
  \node[second,fill=white] at (158,49) {\(1-3{\delta_2}^2/4\)};
  \node[third,fill=white] at (158,19) {\(3{\delta_2}^2/4\)};
  \node at (33,-10) {\({\delta_1}:1\to0\)};
  \node at (132.5,-10) {\({\delta_2}:1\to0\)};
\end{tikzpicture}
\caption{Fractional contributions of fields 2 and 3 to \(\psi_4^{[1]}\) at \(V=V_*\) for the path with \({\gam}^2={\tB}{\tF}/(4V_*^4)\). Field 1 accounts for all of \(\psi_2^{[1]}\) and none of \(\psi_4^{[1]}\) throughout.}
\label{fig:share}
\end{figure}

Figure~\ref{fig:share} shows one such path. We start from another \(SST\) solution for the same curvature and identify points and align tetrads as in Sec.~\ref{sec:wdc}. Field 1 accounts for the first-order vorticity contribution throughout the deformation. Fields 2 and 3 initially share the contribution of shear. The parameters \({\delta_1}\) and \({\delta_2}\) label solutions and are constant in spacetime.

In the first stage (\({\delta_1}:1\to0\)), fields 1 and 2 remain unchanged and share the zeroth-copy scalar \(S\). Only the higher-order corrections to the transverse component of field 3 and to its scalar \(T\) vary. Each field retains its contribution to the first-order curvature. At \({\delta_1}=0\), \(T\) coincides with \(S\). All three fields then share one scalar and the structure changes from \(SST\) to \(SSS\).

In the second stage (\({\delta_2}:1\to0\)), fields 1 and 3 continue to share \(S\), while the scalar of field 2 gradually departs from \(S\), giving the intermediate structure \(STS\). As field 3 weakens, the contribution of field 2 to the first-order transverse tidal field \(\psi_4^{[1]}\) increases. Once field 3 vanishes, field 2 alone reproduces \(\psi_4^{[1]}\). The remaining fields have distinct scalars \(S\) and \(T\), giving the \(ST\) structure.

At constant pressure, the \({\tb}\) term in Eq.~\eqref{eq:flow} makes the shear vary along \(x\), giving rise to a nonzero divergence \(W_y^{[2]}={\tb}/2\) and a transverse acceleration \(a_y^{[2]}={\tb}\). For each fixed \({\tb}\ne0\), the corresponding type I spacetime admits the same continuous deformation, with all four principal null directions distinct throughout. In both cases the auxiliary fields satisfy the source-free field equations and all five Weyl scalars remain unchanged along the path.

\section{Petrov type and the minimal double-copy structure}

\begin{figure}[t]
\centering
\begin{tikzpicture}[x=1pt,y=1pt,font=\footnotesize,inner sep=1pt,line cap=round]
  \definecolor{stcurve}{RGB}{13,76,125}
  \definecolor{sstcurve}{RGB}{168,62,14}
  \node at (52,81) {\textbf{(a)} Minimal structure};
  \node at (184,81) {\textbf{(b)} Type II profiles};
  \draw[black!75] (-1,70)--(106,70);
  \draw[black!55,thin] (-1,53)--(106,53);
  \draw[black!40,thin] (-1,17)--(106,17);
  \draw[black!75] (-1,2)--(106,2);
  \node at (12,61) {Fluid};
  \node at (37,61) {Type};
  \node at (64,61) {\({\tj}=0\)};
  \node at (93,61) {\({\tj}\ne0\)};
  \foreach \yy/\be/\pt in {44/{=0}/II,26/{\ne0}/I}{
    \node at (12,\yy) {\({\tb}\be\)};
    \node at (37,\yy) {\pt};
    \node[stcurve] at (64,\yy) {\(ST\)};
    \node[sstcurve] at (93,\yy) {\(SST\)};
  }
  \node at (25,9) {\(N_{\mathrm{rad}}\)};
  \node[stcurve] at (64,9) {\(\mathbf{2}\)};
  \node[sstcurve] at (93,9) {\(\mathbf{3}\)};
  \begin{scope}[shift={(142,36)},x=94pt,y=34pt]
    \draw[black!70,thin] (0,1)--(0,-1)--(1,-1);
    \draw[black!21,thin] (0,1)--(1,1);
    \foreach \yy in {-1,0,1}{
       \draw[black!72,thin] (-.02,\yy)--(0,\yy) node[left=2pt] {\(\yy\)};
    }
    \foreach \xx/\rr in {0/{1/3},.25/{1/2},.625/{3/4},1/1}{
       \draw[black!72,thin] (\xx,-1)--(\xx,-1.06) node[below=1.5pt] {\(\rr\)};
    }
    \node[rotate=90] at (-.235,0) {\(\mathrm{Im}\,\psi_4^{[2]}/{\tk}^2\)};
    \node at (.51,-1.47) {\(r\)};
    \draw[densely dotted,black!60] (.25,-1)--(.25,0);
    \draw[stcurve,line width=1.1pt] (0,0)--(1,0);
    \draw[sstcurve,line width=1.1pt,dash pattern=on 3pt off 1.8pt]
       plot[domain=0:1,samples=75] (\x,{2-3/(1+2*\x)});
    \fill[black] (.25,0) circle(1.85pt);
    \node[stcurve] at (.72,-.29) {\({\tj}=0\)};
    \node[sstcurve] at (.25,.78) {\({\tj}={\tk}\)};
    \node[stcurve] at (.72,-.64) {slope \(0\)};
    \node[sstcurve,fill=white] at (.25,.47) {slope \(4\)};
  \end{scope}
\end{tikzpicture}
\caption{(a) Petrov type and minimal double-copy structure through second order for the fluids in Eq.~\eqref{eq:flow} with \({\tk}\ne0\). Here \({\tj}=(D\ln p)^{[1]}\) is the first-order fractional rate of pressure change along a fluid worldline, and \({\tb}/2=W_y^{[2]}\) is the second-order divergence of the shear tensor. (b) Radial profiles of the Weyl curvature in two type II spacetimes at \(\tau=x=y=0\). The slopes of \(\mathrm{Im}\,\psi_4^{[2]}/{\tk}^2\) are given at \(r=1/2\).}
\label{fig:compare}
\end{figure}
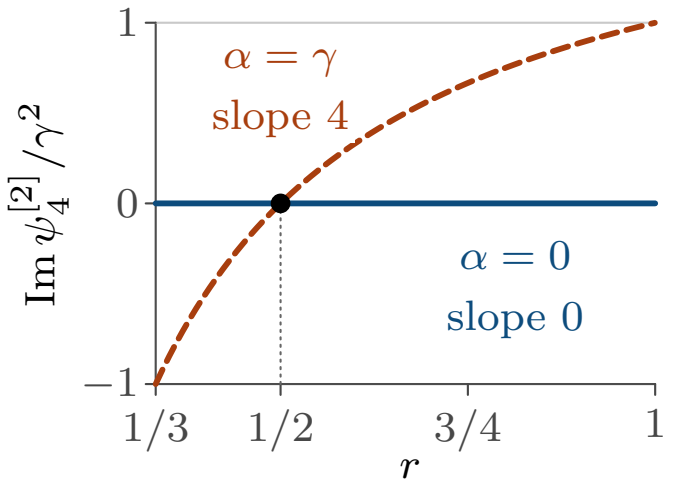

Figure~\ref{fig:compare}(a) shows four cases obtained by independently varying the divergence of the shear tensor and the rate of pressure change along the flow in Eq.~\eqref{eq:flow}, with first-order shear and vorticity held fixed.

At constant pressure, a nonzero divergence of the shear tensor, \(W_y^{[2]}={\tb}/2\), splits the repeated principal null direction and changes type II to type I (see Eq.~\eqref{eq:beta}). The transverse correction \(\mu_0=2\psi_1^{[2]}/{\tB}\) to field 1 reproduces the new \(\psi_1\). The \(ST\) solution thus still accounts for all five Weyl scalars.

If we now hold the divergence of the shear tensor fixed and let the pressure vary along the flow (\({\tj}\ne0\)), the Petrov type is unchanged, but \(\psi_4^{[2]}\) acquires a term \({\tG}/(UV^3)\). Even after the repeated principal null direction splits, two source-free Maxwell fields cannot reproduce this term while keeping \(\psi_2\) unchanged. The minimal structure therefore changes from \(ST\) to \(SST\) for both types.

For general Rindler fluids with nonzero first-order vorticity and shear, we compare the second-order radial profiles using the leading ratio \(V^2\psi_4^{[1]}/\psi_2^{[1]}=6{\tF}/{\tB}\). From Eq.~\eqref{eq:radial}, we obtain
\begin{equation}
\label{eq:radial-difference}
 \left(V^2\psi_4^{[2]}-\frac{6{\tF}}{{\tB}}\psi_2^{[2]}\right)^{\mathrm{rad}}
 =i\omega{\kap}\,UV+\frac{{\tG}}{UV}.
\end{equation}
The term proportional to \(UV\) cannot be reproduced by two source-free Maxwell fields sharing one scalar. The term inversely proportional to \(UV\) arises from the coupling between the rate of pressure change along the flow and the shear. Its coefficient \({\tG}=32(D\ln p)^{[1]}{\kap}\), given in Eq.~\eqref{eq:pressure-coupling}, determines whether a third Maxwell field is needed.

We identify points and align tetrads as in Sec.~\ref{sec:wdc}. Under the assumptions of Eq.~\eqref{eq:order}, the minimum number of Maxwell fields required to reconstruct the Weyl curvature in a neighborhood is
\begin{equation}
\label{eq:minimum}
N_{\mathrm{rad}}=
\begin{cases}
2,&{\tG}=0,\\
3,&{\tG}\neq0.
\end{cases}
\end{equation}
For \({\tG}=0\), the \(ST\) solution holds for any value of the divergence of the shear tensor. The pressure must then be constant along fluid worldlines to first order. For \({\tG}\ne0\), we also rule out three fields sharing a single scalar (\(SSS\)), so the minimal structure is \(SST\).

Figure~\ref{fig:compare}(b) compares the radial profiles of the Weyl curvature in two type II spacetimes. At \(\tau=x=y=0\), both have \(p=1,\ V=2,\ U=-2r\). From Eq.~\eqref{eq:pressure},
\begin{equation}
\label{eq:difference}
\begin{aligned}
\Delta_{\tj}\psi_4^{[2]}&\equiv
 \psi_4^{[2]}({\tj})-\psi_4^{[2]}(0)\\
 &=i{\tj}{\tk}\left(2-\frac1r\right).
\end{aligned}
\end{equation}
At \mbox{\(r=1/2\)}, all five Weyl scalars of the two type II spacetimes agree through second order.
The radial derivatives of the second-order correction to the transverse tidal field differ by \mbox{\(\left.\partial_r\Delta_{\tj}\psi_4^{[2]}\right|_{r=1/2}=4i{\tj}{\tk}\)}. Thus, even when the Weyl curvature agrees at a spacetime point, the number of Maxwell fields needed to reconstruct it nearby may differ. In the two examples shown, two fields are needed at constant pressure (\({\tj}=0\)) and three when the pressure varies along the flow (\({\tj}={\tk}\)).

\section{Conclusions}
The Petrov classification provides an algebraic basis for constructing the Weyl double copy of a gravitational field~\cite{luna,godwave,twistor,hyperwdc}. To reconstruct the Weyl curvature throughout a spacetime region, one must also account for how its components vary from point to point. For Rindler fluids with nonzero first-order vorticity and shear, the \(SS\) structure suffices to reproduce the full Weyl curvature at first order in gradients. At second order, vorticity squared and the coupling of vorticity to shear modify the radial profiles of \(\psi_2\) and \(\psi_4\), respectively. The \(SS\) structure can no longer reproduce both profiles simultaneously.

If the pressure is constant along fluid worldlines to first order, two Maxwell fields with distinct zeroth-copy scalars suffice, giving the minimal structure \(ST\). If the pressure varies along the flow at first order, its coupling to shear, \({\tG}=32(D\ln p)^{[1]}{\kap}\), introduces a term \({\tG}/(UV^3)\) in \(\psi_4^{[2]}\). A third Maxwell field is needed to reproduce this contribution, and the minimal structure becomes \(SST\). This change can occur at fixed Petrov type. 
As an example in Fig.~\ref{fig:compare}(b), even two gravitational fields of the same Petrov type with identical Weyl curvature at a spacetime point require different minimal double-copy structures to reconstruct the curvature in a neighborhood of that point.
Besides, varying the divergence \(W_a\) of the shear tensor can split the repeated principal null direction and change the Petrov type from II to I, while preserving the minimal double-copy structure. 
Spacetimes of different Petrov types can thus have the same minimal structure.

The constant-pressure shear flows studied here admit both \(ST\) and \(SSS\) representations. For both type I and type II spacetimes, we find a continuous path from an \(SST\) solution through an \(SSS\) solution to an \(ST\) solution at fixed Weyl curvature (Fig.~\ref{fig:share}). As the third Maxwell field tends to zero, its contribution to the first-order transverse tidal field \(\psi_4^{[1]}\) is gradually transferred to the second field. All five Weyl scalars remain unchanged throughout.

These results raise several questions. Can the algebraic classification of gravitational fields be extended to account for the constraints that the propagation of source-free Maxwell fields and zeroth-copy scalars imposes on curvature reconstruction? Can the Weyl tensor and a finite number of its covariant derivatives at a spacetime point provide a geometric criterion for predicting the minimal double-copy structure in a neighborhood before solving the auxiliary field equations? More generally, can the Weyl double copy reveal nonlocal information about gravity that the curvature and its derivatives up to any finite order at a spacetime point cannot capture?
It would be interesting to explore these questions in future work.

\section*{Acknowledgments}
This work is supported by the National Natural Science Foundation of China (Grant No. 12375059) and the Project of National Astronomical Observatories, Chinese Academy of Sciences (Grant No. E4TG6601).


\begin{thebibliography}{0}%
\makeatletter
\providecommand \@ifxundefined [1]{%
 \@ifx{#1\undefined}
}%
\providecommand \@ifnum [1]{%
 \ifnum #1\expandafter \@firstoftwo
 \else \expandafter \@secondoftwo
 \fi
}%
\providecommand \@ifx [1]{%
 \ifx #1\expandafter \@firstoftwo
 \else \expandafter \@secondoftwo
 \fi
}%
\providecommand \natexlab [1]{#1}%
\providecommand \enquote  [1]{``#1''}%
\providecommand \bibnamefont  [1]{#1}%
\providecommand \bibfnamefont [1]{#1}%
\providecommand \citenamefont [1]{#1}%
\providecommand \href@noop [0]{\@secondoftwo}%
\providecommand \href [0]{\begingroup \@sanitize@url \@href}%
\providecommand \@href[1]{\@@startlink{#1}\@@href}%
\providecommand \@@href[1]{\endgroup#1\@@endlink}%
\providecommand \@sanitize@url [0]{\catcode `\\12\catcode `\$12\catcode
  `\&12\catcode `\#12\catcode `\^12\catcode `\_12\catcode `\%12\relax}%
\providecommand \@@startlink[1]{}%
\providecommand \@@endlink[0]{}%
\providecommand \url  [0]{\begingroup\@sanitize@url \@url }%
\providecommand \@url [1]{\endgroup\@href {#1}{\urlprefix }}%
\providecommand \urlprefix  [0]{URL }%
\providecommand \Eprint [0]{\href }%
\providecommand \doibase [0]{https://doi.org/}%
\providecommand \selectlanguage [0]{\@gobble}%
\providecommand \bibinfo  [0]{\@secondoftwo}%
\providecommand \bibfield  [0]{\@secondoftwo}%
\providecommand \translation [1]{[#1]}%
\providecommand \BibitemOpen [0]{}%
\providecommand \bibitemStop [0]{}%
\providecommand \bibitemNoStop [0]{.\EOS\space}%
\providecommand \EOS [0]{\spacefactor3000\relax}%
\providecommand \BibitemShut  [1]{\csname bibitem#1\endcsname}%
\let\auto@bib@innerbib\@empty
\end{thebibliography}%


\begin{thebibliography}{99}
\rightskip=0pt plus 1em
\interlinepenalty=10000
\bibitem{klt} H.~Kawai, D.~C.~Lewellen, and S.-H.~H.~Tye, A relation between tree amplitudes of closed and open strings, \href{https://doi.org/10.1016/0550-3213(86)90362-7}{Nucl.\ Phys.\ B \textbf{269}, 1 (1986)}.

\bibitem{bcj} Z.~Bern, J.~J.~M.~Carrasco, and H.~Johansson, New relations for gauge-theory amplitudes, \href{https://doi.org/10.1103/PhysRevD.78.085011}{Phys. Rev. D \textbf{78}, 085011 (2008)}.

\bibitem{bcjgrav} Z.~Bern, J.~J.~M.~Carrasco, and H.~Johansson, Perturbative quantum gravity as a double copy of gauge theory, \href{https://doi.org/10.1103/PhysRevLett.105.061602}{Phys. Rev. Lett. \textbf{105}, 061602 (2010)}.

\bibitem{ckreview} Z.~Bern, J.~J.~Carrasco, M.~Chiodaroli, H.~Johansson, and R.~Roiban, The duality between color and kinematics and its applications, \href{https://doi.org/10.1088/1751-8121/ad5fd0}{J.\ Phys.\ A:\ Math.\ Theor. \textbf{57}, 333002 (2024)}.

\bibitem{ks} R.~Monteiro, D.~O'Connell, and C.~D.~White, Black holes and the double copy, \href{https://doi.org/10.1007/JHEP12(2014)056}{JHEP \textbf{12} (2014) 056}.

\bibitem{taub} A.~Luna, R.~Monteiro, D.~O'Connell, and C.~D.~White, The classical double copy for Taub-NUT spacetime, \href{https://doi.org/10.1016/j.physletb.2015.09.021}{Phys. Lett. B \textbf{750}, 272 (2015)}.

\bibitem{ksbg} N.~Bahjat-Abbas, A.~Luna, and C.~D.~White, The Kerr--Schild double copy in curved spacetime, \href{https://doi.org/10.1007/JHEP12(2017)004}{JHEP \textbf{12} (2017) 004}.

\bibitem{ksmax} M.~Carrillo González, R.~Penco, and M.~Trodden, The classical double copy in maximally symmetric spacetimes, \href{https://doi.org/10.1007/JHEP04(2018)028}{JHEP \textbf{04} (2018) 028}.

\bibitem{luna} A.~Luna, R.~Monteiro, I.~Nicholson, and D.~O'Connell, Type D spacetimes and the Weyl double copy, \href{https://doi.org/10.1088/1361-6382/ab03e6}{Class.\ Quantum Grav. \textbf{36}, 065003 (2019)}.

\bibitem{godwave} H.~Godazgar, M.~Godazgar, R.~Monteiro, D.~Peinador Veiga, and C.~N.~Pope, Weyl double copy for gravitational waves, \href{https://doi.org/10.1103/PhysRevLett.126.101103}{Phys.\ Rev.\ Lett. \textbf{126}, 101103 (2021)}.

\bibitem{ems} D.~A.~Easson, T.~Manton, and A.~Svesko, Sources in the Weyl double copy, \href{https://doi.org/10.1103/PhysRevLett.127.271101}{Phys.\ Rev.\ Lett. \textbf{127}, 271101 (2021)}.

\bibitem{emsem} D.~A.~Easson, T.~Manton, and A.~Svesko, Einstein--Maxwell theory and the Weyl double copy, \href{https://doi.org/10.1103/PhysRevD.107.044063}{Phys.\ Rev.\ D \textbf{107}, 044063 (2023)}.

\bibitem{derivs} K.~Armstrong-Williams, N.~Moynihan, and C.~D.~White, Deriving Weyl double copies with sources, \href{https://doi.org/10.1007/JHEP03(2025)121}{JHEP \textbf{03} (2025) 121}.

\bibitem{white} C.~D.~White, Twistorial foundation for the classical double copy, \href{https://doi.org/10.1103/PhysRevLett.126.061602}{Phys.\ Rev.\ Lett. \textbf{126}, 061602 (2021)}.

\bibitem{twistor} E.~Chacón, S.~Nagy, and C.~D.~White, The Weyl double copy from twistor space, \href{https://doi.org/10.1007/JHEP05(2021)239}{JHEP \textbf{05} (2021) 239}.

\bibitem{locality} A.~Luna, N.~Moynihan, and C.~D.~White, Why is the Weyl double copy local in position space? \href{https://doi.org/10.1007/JHEP12(2022)046}{JHEP \textbf{12} (2022) 046}.

\bibitem{flrwbg} Y.-C.~Wang, J.-R.~Zhang, T.~Manton, and Y.-L.~Zhang, Towards a gauge theory correspondence for spatially flat FLRW cosmology, \href{https://arxiv.org/abs/2612.24162}{arXiv:2612.24162 (2026)}.

\bibitem{flrwpert} Y.-C.~Wang, J.-R.~Zhang, T.~Manton, and Y.-L.~Zhang, A Gauge Theory Correspondence for the Perturbed Universe, \href{https://arxiv.org/abs/2612.41190}{arXiv:2612.41190 (2026)}.

\bibitem{penrose} R.~Penrose, A spinor approach to general relativity, \href{https://doi.org/10.1016/0003-4916(60)90021-X}{Ann. Phys. (N.Y.) \textbf{10}, 171 (1960)}.

\bibitem{optics} T.~Chrobok and V.~Perlick, Classification of image distortions in terms of Petrov types, \href{https://doi.org/10.1088/0264-9381/18/15/318}{Class. Quantum Grav. \textbf{18}, 3059 (2001)}.

\bibitem{petrov} A.~Z.~Petrov, The classification of spaces defining gravitational fields, \href{https://doi.org/10.1023/A:1001910908054}{Gen. Relativ. Gravit. \textbf{32}, 1665 (2000)}.

\bibitem{hanfree} S.~Han, Weyl double copy and massless free-fields in curved spacetimes, \href{https://doi.org/10.1088/1361-6382/ac96c2}{Class.\ Quantum Grav. \textbf{39}, 225009 (2022)}.

\bibitem{hanlambda} S.~Han, The Weyl double copy in vacuum spacetimes with a cosmological constant, \href{https://doi.org/10.1007/JHEP09(2022)238}{JHEP \textbf{09} (2022) 238}.

\bibitem{bhmr} S.~Bhattacharyya, S.~Minwalla, V.~E.~Hubeny, and M.~Rangamani, Nonlinear fluid dynamics from gravity, \href{https://doi.org/10.1088/1126-6708/2008/02/045}{JHEP \textbf{02} (2008) 045}.

\bibitem{bmw} S.~Bhattacharyya, S.~Minwalla, and S.~R.~Wadia, The incompressible non-relativistic Navier--Stokes equation from gravity, \href{https://doi.org/10.1088/1126-6708/2009/08/059}{JHEP \textbf{08} (2009) 059}.

\bibitem{efo} C.~Eling, I.~Fouxon, and Y.~Oz, The incompressible Navier--Stokes equations from black hole membrane dynamics, \href{https://doi.org/10.1016/j.physletb.2009.09.028}{Phys. Lett. B \textbf{680}, 496 (2009)}.

\bibitem{bredberg} I.~Bredberg, C.~Keeler, V.~Lysov, and A.~Strominger, From Navier--Stokes to Einstein, \href{https://doi.org/10.1007/JHEP07(2012)146}{JHEP \textbf{07} (2012) 146}.

\bibitem{cmstnr} G.~Compère, P.~McFadden, K.~Skenderis, and M.~Taylor, The holographic fluid dual to vacuum Einstein gravity, \href{https://doi.org/10.1007/JHEP07(2011)050}{JHEP \textbf{07} (2011) 050}.

\bibitem{brsss} R.~Baier, P.~Romatschke, D.~T.~Son, A.~O.~Starinets, and M.~A.~Stephanov, Relativistic viscous hydrodynamics, conformal invariance, and holography, \href{https://doi.org/10.1088/1126-6708/2008/04/100}{JHEP \textbf{04} (2008) 100}.

\bibitem{haack} M.~Haack and A.~Yarom, Nonlinear viscous hydrodynamics in various dimensions using AdS/CFT, \href{https://doi.org/10.1088/1126-6708/2008/10/063}{JHEP \textbf{10} (2008) 063}.

\bibitem{arbdim} S.~Bhattacharyya, R.~Loganayagam, I.~Mandal, S.~Minwalla, and A.~Sharma, Conformal nonlinear fluid dynamics from gravity in arbitrary dimensions, \href{https://doi.org/10.1088/1126-6708/2008/12/116}{JHEP \textbf{12} (2008) 116}.

\bibitem{hyrel} M.~Haack and A.~Yarom, Universality of second order transport coefficients from the gauge--string duality, \href{https://doi.org/10.1016/j.nuclphysb.2008.12.028}{Nucl.\ Phys.\ B \textbf{813}, 140 (2009)}.

\bibitem{kanits} I.~Kanitscheider and K.~Skenderis, Universal hydrodynamics of non-conformal branes, \href{https://doi.org/10.1088/1126-6708/2009/04/062}{JHEP \textbf{04} (2009) 062}.

\bibitem{romat} P.~Romatschke, Relativistic viscous fluid dynamics and non-equilibrium entropy, \href{https://doi.org/10.1088/0264-9381/27/2/025006}{Class.\ Quantum Grav. \textbf{27}, 025006 (2010)}.

\bibitem{logan} R.~Loganayagam, Entropy current in conformal hydrodynamics, \href{https://doi.org/10.1088/1126-6708/2008/05/087}{JHEP \textbf{05} (2008) 087}.

\bibitem{bhentropy} S.~Bhattacharyya, V.~E.~Hubeny, R.~Loganayagam, G.~Mandal, S.~Minwalla, T.~Morita, M.~Rangamani, and H.~S.~Reall, Local fluid dynamical entropy from gravity, \href{https://doi.org/10.1088/1126-6708/2008/06/055}{JHEP \textbf{06} (2008) 055}.

\bibitem{bhneut} S.~Bhattacharyya, Constraints on the second order transport coefficients of an uncharged fluid, \href{https://doi.org/10.1007/JHEP07(2012)104}{JHEP \textbf{07} (2012) 104}.

\bibitem{banerjee} N.~Banerjee, J.~Bhattacharya, S.~Bhattacharyya, S.~Jain, S.~Minwalla, and T.~Sharma, Constraints on fluid dynamics from equilibrium partition functions, \href{https://doi.org/10.1007/JHEP09(2012)046}{JHEP \textbf{09} (2012) 046}.

\bibitem{jensen} K.~Jensen, M.~Kaminski, P.~Kovtun, R.~Meyer, A.~Ritz, and A.~Yarom, Towards Hydrodynamics without an Entropy Current, \href{https://doi.org/10.1103/PhysRevLett.109.101601}{Phys.\ Rev.\ Lett. \textbf{109}, 101601 (2012)}.

\bibitem{ricci1} M.~M.~Caldarelli, J.~Camps, B.~Goutéraux, and K.~Skenderis, AdS/Ricci-flat correspondence and the Gregory--Laflamme instability, \href{https://doi.org/10.1103/PhysRevD.87.061502}{Phys.\ Rev.\ D \textbf{87}, 061502(R) (2013)}.

\bibitem{ricci2} M.~M.~Caldarelli, J.~Camps, B.~Goutéraux, and K.~Skenderis, AdS/Ricci-flat correspondence, \href{https://doi.org/10.1007/JHEP04(2014)071}{JHEP \textbf{04} (2014) 071}.

\bibitem{chirco} G.~Chirco, C.~Eling, and S.~Liberati, Higher curvature gravity and the holographic fluid dual to flat spacetime, \href{https://doi.org/10.1007/JHEP08(2011)009}{JHEP \textbf{08} (2011) 009}.

\bibitem{emoGB} C.~Eling, A.~Meyer, and Y.~Oz, Local entropy current in higher curvature gravity and Rindler hydrodynamics, \href{https://doi.org/10.1007/JHEP08(2012)088}{JHEP \textbf{08} (2012) 088}.

\bibitem{caiGB} R.-G.~Cai, Q.~Yang, and Y.-L.~Zhang, Petrov type I condition and Rindler fluid in vacuum Einstein--Gauss--Bonnet gravity, \href{https://doi.org/10.1007/JHEP12(2014)147}{JHEP \textbf{12} (2014) 147}.

\bibitem{kmm} C.~Keeler, T.~Manton, and N.~Monga, From Navier--Stokes to Maxwell via Einstein, \href{https://doi.org/10.1007/JHEP08(2020)147}{JHEP \textbf{08} (2020) 147}.

\bibitem{wang1} Y.-C.~Wang, J.-R.~Zhang, and Y.-L.~Zhang, The Weyl double copy for relativistic Rindler fluids, \href{https://arxiv.org/abs/2609.29922}{arXiv:2609.29922 (2026)}.

\bibitem{km} C.~Keeler and N.~Monga, Type-II spacetimes and the double copy for fluids metrics, \href{https://doi.org/10.1103/6h4v-3l3r}{Phys.\ Rev.\ D \textbf{112}, 044045 (2025)}.

\bibitem{wang2} Y.-C.~Wang, J.-R.~Zhang, and Y.-L.~Zhang, The type-II double copy for relativistic Rindler fluids, \href{https://arxiv.org/abs/2611.30242}{arXiv:2611.30242 (2026)}.

\bibitem{kasner} B.~Kent and A.~Zimmerman, New framework for classical double copies, \href{https://doi.org/10.1103/xn1j-ddcc}{Phys.\ Rev.\ Lett. \textbf{135}, 141501 (2025)}.

\bibitem{pirani} F.~A.~E.~Pirani, Republication of: On the physical significance of the Riemann tensor, \href{https://doi.org/10.1007/s10714-009-0787-9}{Gen. Relativ. Gravit. \textbf{41}, 1215 (2009)}.

\bibitem{bkls} I.~Bredberg, C.~Keeler, V.~Lysov, and A.~Strominger, Wilsonian approach to fluid/gravity duality, \href{https://doi.org/10.1007/JHEP03(2011)141}{JHEP \textbf{03} (2011) 141}.

\bibitem{lysov} V.~Lysov and A.~Strominger, From Petrov--Einstein to Navier--Stokes, \href{https://arxiv.org/abs/1104.5502}{arXiv:1104.5502 (2011)}.

\bibitem{clyz} R.-G.~Cai, L.~Li, Q.~Yang, and Y.-L.~Zhang, Petrov type I condition and dual fluid dynamics, \href{https://doi.org/10.1007/JHEP04(2013)118}{JHEP \textbf{04} (2013) 118}.

\bibitem{cai} R.-G.~Cai, Q.~Yang, and Y.-L.~Zhang, Petrov type I spacetime and dual relativistic fluids, \href{https://doi.org/10.1103/PhysRevD.90.041901}{Phys. Rev. D \textbf{90}, 041901(R) (2014)}.

\bibitem{cmst} G.~Compère, P.~McFadden, K.~Skenderis, and M.~Taylor, The relativistic fluid dual to vacuum Einstein gravity, \href{https://doi.org/10.1007/JHEP03(2012)076}{JHEP \textbf{03} (2012) 076}.

\bibitem{emo} C.~Eling, A.~Meyer, and Y.~Oz, The relativistic Rindler hydrodynamics, \href{https://doi.org/10.1007/JHEP05(2012)116}{JHEP \textbf{05} (2012) 116}.

\bibitem{mo} A.~Meyer and Y.~Oz, Constraints on Rindler hydrodynamics, \href{https://doi.org/10.1007/JHEP07(2013)090}{JHEP \textbf{07} (2013) 090}.

\bibitem{by} J.~D.~Brown and J.~W.~York, Jr., Quasilocal energy and conserved charges derived from the gravitational action, \href{https://doi.org/10.1103/PhysRevD.47.1407}{Phys. Rev. D \textbf{47}, 1407 (1993)}.

\bibitem{np} E.~Newman and R.~Penrose, An approach to gravitational radiation by a method of spin coefficients, \href{https://doi.org/10.1063/1.1724257}{J. Math. Phys. \textbf{3}, 566 (1962)}.

\bibitem{ghp} R.~Geroch, A.~Held, and R.~Penrose, A space-time calculus based on pairs of null directions, \href{https://doi.org/10.1063/1.1666410}{J. Math. Phys. \textbf{14}, 874 (1973)}.

\bibitem{hyperwdc} E.~Chacón, H.~García-Compeán, and G.~Robles, Hyper-Hermitian Weyl double copy, \href{https://doi.org/10.1007/JHEP05(2025)202}{JHEP \textbf{05} (2025) 202}.

\end{thebibliography}
\end{document}